\documentclass[twocolumn,showpacs,superscriptaddress,10pt]{revtex4-1}
\usepackage{amsmath}
\usepackage{amssymb}
\usepackage{graphicx}
\usepackage{subfigure}
\usepackage{color}
\usepackage{physics}
\usepackage{braket}
\usepackage[colorlinks=true,linkcolor=red,urlcolor=blue,citecolor=blue]{hyperref}
\hypersetup{pdftitle={Structural, electronic and magnetic properties of 
                      iron carbonitrides $ {\rm FeC_{1-x}N_x} $ compounds from 
                      first principles}}

\hypersetup{pdfdisplaydoctitle}

\begin{document}
\title{Structural, electronic and magnetic properties of iron
  carbonitrides $ {\rm FeC_{1-x}N_x} $ compounds  from first
  principles}
\author{Rebiha Moussouni}
\affiliation{Theoretical Physics Laboratory, 
             Department of Physics, 
             University of B\'ejaia, 
             B\'ejaia, Algeria}
\author{Fares Benissad}
\affiliation{Theoretical Physics Laboratory, 
             Department of Physics, 
             University of B\'ejaia, 
             B\'ejaia, Algeria}
\author{Abdesalem Houari}
\email[corresponding author:]{abdeslam.houari@univ-bejaia.dz}
\affiliation{Theoretical Physics Laboratory, 
             Department of Physics, 
             University of B\'ejaia, 
             B\'ejaia, Algeria}
\author{Volker Eyert}
\affiliation{Materials Design SARL, 92120 Montrouge, France}
\date{\today} 
\begin{abstract}
The results of first principles calculations as based on density functional 
theory investigating the impact of nitrogen substitution for carbon on the 
structural, electronic and magnetic properties of ordered iron carbonitrides 
$ {\rm FeC _{1-x}N_x} $ ($ {\rm x = 0, 0.25, 0.5, 0.75} $, and 1) in the 
rocksalt- and zincblende-type structures are reported. In the former, 
nitrogen insertion causes increase of the cell volume and the ferromagnetic 
moment, whereas the latter displays a decreasing volume without magnetic 
ordering (except for the case $ {\rm x = 0.25} $). While for all compositions 
the zincblende-derived structures form the ground state, the rocksalt-type 
structures are expected to form at increased pressures. Site-, orbital-, and 
spin-resolved densities of states indicate covalent bonding with distinct 
splitting of the Fe $ 3d $ states into their $ e_g $ and $ t_{2g} $ manifolds. 
Interestingly, electronic correlations as included within the GGA$+U$ approach 
cause distinct changes of the partial DOS for the rocksalt-derived structures 
but have almost no effect for the zincblende-type structures. 
\end{abstract}
\maketitle 
%
\section{Introduction}
\label {I}

Carbides, nitrides, and carbonitrides belong to the family of interstitial 
compounds, where non-metal atoms like carbon and nitrogen are occupying the 
interstitial sites of the metallic lattice. They have several interesting 
physical and chemical properties, rendering them very attractive for practical
applications. In particular, their high hardness and melting point make 
these compounds good candidates as high pressure/temperature coatings 
\cite{Navinsek01}. Furthermore, the discovery of platinum-like 
electrochemical properties has opened a door to their potential applications 
in catalysis \cite{Levy73}. In general, their excellent electrochemical 
properties have made them ideal candidates for energy storage and conversion 
\cite{Zhong16}.

The late transition metals are reported to form rocksalt structure
carbides, nitrides, and carbonitrides \cite{Kapoor95,Eslamloo96}. 
Their properties have been widely investigated both experimentally 
and theoretically 
\cite{Eslamloo96,Yang18,Hlavacek91,Andrievskii81,Eberhart96,Houari07,Houari07_bis,Houari08}.
Some of them have been found to exhibit interesting magnetic properties  
such as half-metallic ferromagnetism, which offers exciting applications 
in spintronics \cite{Mavromaras94,Houari10,Benissad21}.

Iron mononitride FeN as synthesized by sputtering techniques has been
first reported experimentally to adopt a rocksalt structure with a lattice 
constant of 4.53~\AA \cite{Oueldennaoua85,Nakagawa91,Rissanen98}. In a
subsequent investigation, Suzuki {\it et al.} were able to synthesize 
FeN in the zincblende crystal structure with a lattice constant of 
4.33~\AA \cite{Suzuki93}. Its magnetic properties were investigated by 
means of M\"o\ss bauer spectroscopy. While rocksalt FeN has been reported 
as an antiferromagnet~\cite{Nakagawa91,Hinomura98}, it was found to show 
micromagnetic behavior in the zincblende structure \cite{Suzuki93}. Recently, 
FeN has been also synthesized in the NiAs crystal structure \cite{Clark17}.

In contrast, the monocarbide appears to be less well examined. In general, 
all late transition metal monocarbides turned out to be highly unstable,  
which is explained by the increased filling of their antibonding states 
\cite{Oyama96,Wang16}. To our knowledge, only Cusenza {\it et al.}\ have 
reported the synthesis of rocksalt FeC thin films by pulsed laser deposition 
with a lattice parameter of 4.58~\AA \cite{Cusenza09}. However, these authors 
also mentioned deviations from stoichiometry on increasing film thickness. 

For a better understanding of the physical properties of both FeN and 
FeC, a variety of first principles investigations have been performed. 
Early calculations of the cohesive properties of transition-metal 
monocarbides and mononitrides with the rocksalt structure, which were
based on the local density approximation, predicted FeC to be a
non-magnetic metal \cite{Haglund91,Haglund93}. Subsequent calculations 
based on the generalized gradient approximation led to the same result 
and a lattice constant of 3.95~\AA \ as well as a bulk modulus of 
379.7~GPa \cite{Paduani08}. These predictions were confirmed by recent 
calculations using more sophisticated functionals such as meta-GGA, 
GGA$+U$, and hybrid functionals, which found the calculated ground state 
of rocksalt FeC to be a non-magnetic metal with a lattice constant of
4.08~\AA \cite{Liu16,Byeong06,Szymanski19}.

The increased interest in FeN as compared to FeC is reflected by a 
larger number of computations. However, the results are diverse. 
While some authors report FeN to be a ferromagnetic metal in the 
rocksalt structure albeit with a considerably reduced lattice
constant than reported experimentally \cite{Houari07,Filippetti99}
(Houari {\em et al.}\ found a lattice constant of 4.11~\AA \ and a
magnetic moment of 2.62~$\mu_B$ per formula unit), Kong reported an 
antiferromagnetic ground state \cite{Kong00}. In contrast, some other 
calculations predicted FeN to be more stable in the 
zincblende structure \cite{Eck99,Lukashev04}. Recently, a study by 
Sharina {\em et al.}\ comparing five different structures (RS, ZB, 
CsCl, wurtzite, and NiAs) have confirmed this prediction \cite{Sharina19}.  
However, the authors argued that a phase transition (from ZB to NiAs) 
may occur at a pressure of about 25~GPa. While the RS and NiAs structures 
are found to be ferromagnetically ordered (with magnetic moments of
2.27~$\mu_B$ and 1.61~$\mu_B$, respectively), the three other
structures were found to be non-magnetic \cite{Sharina19}.

In the case of iron carbonitrides experimental data are lacking, even 
though it has been mentioned that their physical and chemical properties 
and their thermodynamic stability are much improved as compared to their 
end-member compounds $ {\rm FeC} $ and $ {\rm FeN} $ \cite{AbdelRahman04}. 
Zhao {\it et al.}\ synthesized hexagonal iron carbonitride nanoparticles 
and reported improved magnetic properties compared to iron nitride 
\cite{Zhao96}. From neutron diffraction 
$ \epsilon $-$ {\rm Fe_3(N_{0.80}C_{0.20})_2} $ has been identified as 
a soft ferromagnetic material \cite{Leineweber01}. Electronic structure 
calculations for $ {\rm Fe_6(N_{1-x}C_x)_2} $ found increased thermodynamic 
stability and lattice parameters but a decreasing magnetic moment with 
increasing carbon substitution \cite{Yan12}. Similar calculations have 
identified hexagonal $ {\rm Fe_6C_{1-x}N_x} $ as ferromagnetic metals 
\cite{Chen14}. Nevertheless, so far no monocarbonitride phase 
$ {\rm FeC_{1-x}N_x} $ seems to have been synthesized. 

The present work deals with monocarbonitrides having the general
formula $ {\rm FeC_{1-x}N_x} $ with $ x=0, 0.25, 0.5, 0.75, $ and 1. 
Focusing on ordered structures, i.e., disregarding random occupations 
of the lattice sites, we will investigate the influence of carbon
substitution by nitrogen on the structural and electronic properties
and the magnetic order. In doing so, we restrict our considerations 
to the rocksalt and zincblende structures, i.e., on octahedral and 
tetrahedral environments, respectively, and the relative stability 
of these two especially as a function of composition.

\section{Theory and Computational Method}
\label{asw}

The calculations were performed within density functional theory 
\cite{DFT1,DFT2} with exchange-correlation effects accounted for by 
the generalized gradient approximation (GGA) in the parametrization 
by Perdew, Burke, and Ernzerhof (PBE) \cite{perdew96a}. 

In a first step, full structure relaxations (of the atomic positions 
as well as the unit cell shape and volume) were carried out for all 
compounds. The total-energy and force calculations were performed using 
the Vienna Ab-initio Simulation Package (VASP) \cite{vasp}. The
single-particle equations were solved using the projector-augmented
wave (PAW) method \cite{paw,vasppaw} with a plane-wave basis with a
cutoff of 520 eV. The Brillouin zone was sampled using an equidistant 
grid with a spacing below 0.2 \AA$^{-1}$ leading to 
$ 9 \times 9 \times 9 $ {\bf k}-points for both the rocksalt and 
zincblende structures, and the energy integration was performed using 
a Gaussian smearing of 0.05 eV. The electronic iterations were 
converged to $ 10^{-6} $ eV.

Calculations of the electronic structure and the magnetic properties 
were carried out using the full-potential augmented spherical wave (ASW) 
method in its scalar-relativistic implementation \cite{aswrev,aswbook}. 
Self-consistence was achieved when the variation of the atomic charges 
was smaller than $ 10^{-8} $ electrons and the variation of the total 
energy was smaller than $ 10^{-8} $ Ryd \cite{CA}. Brillouin zone integrations
were performed using the linear tetrahedron method \cite{bloechl94} with 
$ 14 \times 14 \times 14 $ {\bf k}-points within the Brillouin zones of 
the conventional cells. 

To capture the possible effects of strong static correlations, the standard 
GGA calculations were complemented by calculations using the GGA+$U$ method. 
As well known, one of the major issue of the latter approach is the 
double-counting (DC) term, which is not uniquely defined \cite{Himmetoglu13}. 
The present calculations were carried out within the so-called 
{\it around mean-field} (AMF) approach \cite{Anisimov91} method. 
While the determination of the onsite Coulomb and exchange parameters 
$ U $ and $ J $ is possible in principle but rather cumbersome
\cite{Gunnarsson89,Hybertsen89,Gunnarsson90,Springer98,Kotani00,Aryasetiawan06}
they are often selected from comparison to experimental data. For the 
present study we used $ U = 3 $~eV and $ J = 0.6 $~eV based on previous
investigations on FeO \cite{Cococcioni04,Fang99,Fang98,Mazin97}, which 
is usually regarded as stronger correlated than the Fe carbides and
nitrides and for which {\it ab-initio} linear response computations of the 
Hubbard $ U $ have led to a value of $\sim$ 4 eV \cite{Cococcioni04}.

\section{Results and Discussions}
\label{results}

\subsection{Structural stability}

To start with, we discuss the ordered ground-state structures of 
$ {\rm FeC_{1-x}N_x} $ in the conventional cubic cell as determined 
from full structure relaxations using VASP. Both spin-degenerate 
(``non-magnetic'') and spin-polarized (ferromagnetic) calculations were 
performed. The results obtained from these relaxations are summarized 
in Table~\ref{table1}.
\begin{table}[htb]
\caption{Calculated lattice constants (in \AA) and ground-state energy 
         differences per conventional cell (in eV) as obtained from 
         the VASP calculations.}
\label{table1} 
\begin{ruledtabular}
\begin{tabular}{l|c|c|c|c|c|}
        & \multicolumn{2}{c|}{RS-type} & \multicolumn{2}{c|}{ZB-type} &  \\
\cline{2-3} \cline{4-5}
$ {\rm FeC_{1-x}N_x} $ & NM & FM & NM & FM & $ E_{\rm ZB} - E_{\rm RS}$  \\
\hline
\underline{\bf x = 0}    &       &       &       &       &        \\
GGA                      & 3.992 & 3.992 & 4.254 & 4.254 & -0.954 \\
\hline                                                
\underline{\bf x = 0.25} &       &       &       &       &        \\
GGA                      & 3.994 & 4.010 & 4.250 & 4.250 & -1.634 \\
\hline                                                
\underline{\bf x = 0.50} &       &       &       &       &        \\ 
GGA                      & 3.998 & 4.029 & 4.244 & 4.245 & -2.451 \\
\hline                                                
\underline{\bf x = 0.75} &       &       &       &       &        \\ 
GGA                      & 3.999 & 4.031 & 4.239 & 4.239 & -2.748 \\
\hline                                                 
\underline{\bf x = 1}    &       &       &       &       &        \\ 
GGA                      & 4.000 & 4.083 & 4.234 & 4.234 & -3.074 \\
\end{tabular}
\end{ruledtabular}
\end{table}

The atomic positions were found to be almost identical to those of the 
perfect lattice. According to the ground state total energy differences, 
the ZB-type crystal structure is found more stable than RS-type structure 
for all compounds. The computed lattice parameter of the RS-type structure 
is slightly increasing with increasing nitrogen content. In contrast, in 
the ZB-type structure the trend is reversed and the lattice parameter of 
FeN is about 0.5\% smaller than that of FeC. For FeN the calculated  
ground-state structure results are in agreement with experimental findings
\cite{Hinomura98,Nakagawa91} as well as theoretical calculations 
\cite{Haglund91,Szymanski19,Byeong06}. In contrast, as mentioned above 
experimental work on carbides~\cite{Cusenza09} has reported FeC to 
crystallize in RS-type structure, which is not in line with our present 
prediction. However, these results referred to thin films synthesized by 
pulsed laser deposition with deviations from stoichiometry observed with 
increasing film thickness. 

\subsection{Magnetic ordering}

With the ground-state structures at hand the electronic and magnetic 
properties could be addressed. To this end, the VASP calculations were 
complemented by calculations using the ASW method together with both 
the GGA-PBE and GGA+$U$ functionals. The results obtained for the 
magnetic properties are summarized in Table~\ref{table2}.
\begin{table}[htb]
\caption{Total energies differences (in eV) between spin-polarized 
         ferromagnetic (FM) and spin-degenerate ``non-magnetic'' 
         (NM) states of both structure types and magnetic moments 
         per conventional cell $ M $ (in $\mu_{\rm B}$). For each 
         value of x the respective first line refers to the VASP 
         results while the respective second and third line refer 
         to the ASW calculations using GGA and GGA$+U$.} 
\label{table2} 
\begin{ruledtabular}
\begin{tabular}{l|l|l|l|l|}
        & \multicolumn{2}{c|}{RS-type} & \multicolumn{2}{c|}{ZB-type} \\
\cline{2-3} \cline{4-5}
$ {\rm FeC_{1-x}N_x} $ & $ E_{\rm FM} - E_{\rm NM} $ & $ M $ &
                         $ E_{\rm FM} - E_{\rm NM} $ & $ M $ \\
\hline
\underline{\bf x = 0}    &        &       &        &       \\
GGA                      &  0     &  0    &  0     & 0     \\
GGA                      &  0     &  0    &  0     & 0     \\
GGA+$U$                  &  0     &  0    &  0     & 0     \\
\hline
\underline{\bf x = 0.25} &        &       &        &       \\
GGA                      & -0.155 &  0.50 & -0.0002 & 0.33  \\
GGA                      & -0.128 &  0.45 & -0.004 & 0.60  \\
GGA+$U$                  & -0.704 &  0.35 & -0.006 & 0.84  \\
\hline
\underline{\bf x = 0.50} &        &       &        &       \\ 
GGA                      & -0.199 &  5.65 &  0     & 0     \\
GGA                      & -0.279 &  5.78 &  0     & 0     \\
GGA+$U$                  & -0.809 &  5.48 &  0     & 0     \\
\hline
\underline{\bf x = 0.75} &        &       &        &       \\ 
GGA                      & -0.531 &  6.35 &  0     & 0     \\ 
GGA                      & -0.465 &  5.85 &  0     & 0     \\
GGA+$U$                  & -0.732 &  5.19 &  0     & 0     \\
\hline
\underline{\bf x = 1}    &        &       &        &       \\ 
GGA                      & -0.938 &  9.80 &  0     & 0     \\
GGA                      & -1.047 &  8.95 &  0     & 0     \\
GGA+$U$                  & -1.272 &  4.52 &  0     & 0     \\
\end{tabular}
\end{ruledtabular}
\end{table}
Overall there is good agreement of the results obtained from VASP and 
ASW with respect to both the energy differences between the spin-polarized 
and spin-degenerate cases and the magnetic moments per cell. We attribute 
the remaining differences to the different approaches underlying these 
methods. 

As a result of these calculations, in the rocksalt-type structure all 
compounds except for $ {\rm FeC} $ prefer a finite magnetic moment. 
Both the stability of the ferromagnetic state and the size of the 
magnetic moment increase with increasing nitrogen content.  

In contrast, no finite magnetic moment is found for all compounds 
the only excpetion being the case $ {\rm x = 0.25} $, where however 
the ferromagnetic states is almost degenerate with the spin-degenerate 
case.

\subsection{Electronic properties of  $ {\rm \bf {FeC_{1-x}N_x}} $ }

Next we turn to an analysis of the impact of carbon substitution by 
nitrogen on the electronic and magnetic properties of the iron carbonitrides 
in terms of site-, orbital-, and spin-resolved electronic densities of 
states (DOS) of both the rocksalt- and zincblende-derived structures as 
obtained from the ASW calculations with both the GGA and GGA$+U$ 
functional. 

\begin{figure*}[htb]
\begin{center}
\includegraphics[width=0.8\textwidth,height=10cm]{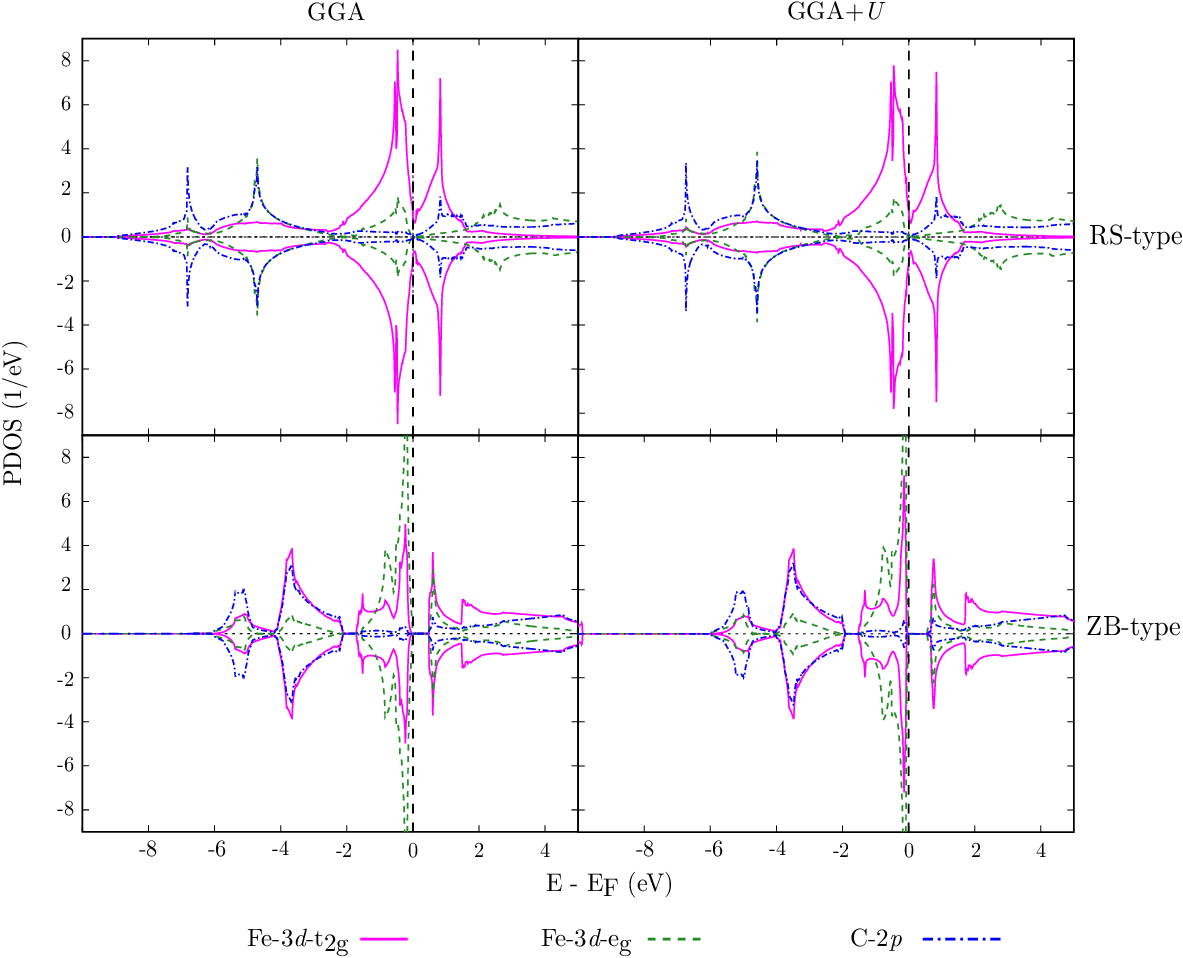}
\caption{(Color online) Site-, orbital-, and spin-projected DOS  of 
         $ {\rm FeC} $ in the rocksalt (RS) and the zincblende (ZB)
         structures.}
\label{fig2}
\end{center}
\end{figure*}

To begin with, we display the partial DOS of $ {\rm FeC} $ in Fig.\ 
\ref{fig2}.  
According to the partial DOS the C $ 2p $ states of RS-type $ {\rm FeC} $ 
are located in the low-energy region of the valance band.  As a result of 
the octahedral crystal field generated by the carbon atoms the Fe $ 3d $ 
states are split into $ e_g $ and $ t_{2g} $ contributions. Due to their 
stronger overlap with the C $ 2p $ states the former fall into filled 
$ \sigma $-bonding (between -6~eV and -3~eV) and empty $ \sigma $-antibonding 
states (above +2~eV). In contrast, the essentially non-bonding Fe $ t_{2g} $ 
states dominate in the energy region near the Fermi level. In the tetrahedral 
environment formed by the carbon atoms in the zincblende structure the 
role of the $ e_g $ and $ t_{2g} $ states is reversed but the overall 
situation is very similar. However, differences between both structures 
show up at the Fermi level. While $ {\rm FeC} $ in the rocksalt structure 
displays a finite DOS at $ E_{\rm F} $ causing semimetallic behavior, the 
finite band gap of about 0.6~eV classifies $ {\rm FeC} $ in the zincblende 
structure as a semiconductor. Especially the latter is a consequence of the 
splitting of the $ t_{2g} $ DOS into peaks below and above the Fermi level 
due to different hybridizations with the ligand $ 2p $ states. In general, 
such an interplay between magnetic ordering and effect of covalency are 
described within the concept of {\it covalent magnetism} \cite{mohn03}.

The results obtained from GGA$+U$ calculations resemble those from the 
GGA calculations and thereby underline the almost vanishing role of 
electronic correlations in these compounds. This is noteworthy especially 
in view of the strong correlations witnessed in many transition-metal 
oxides. 

\begin{figure*}[htb]
\begin{center}
\includegraphics[width=0.8\textwidth,height=10cm]{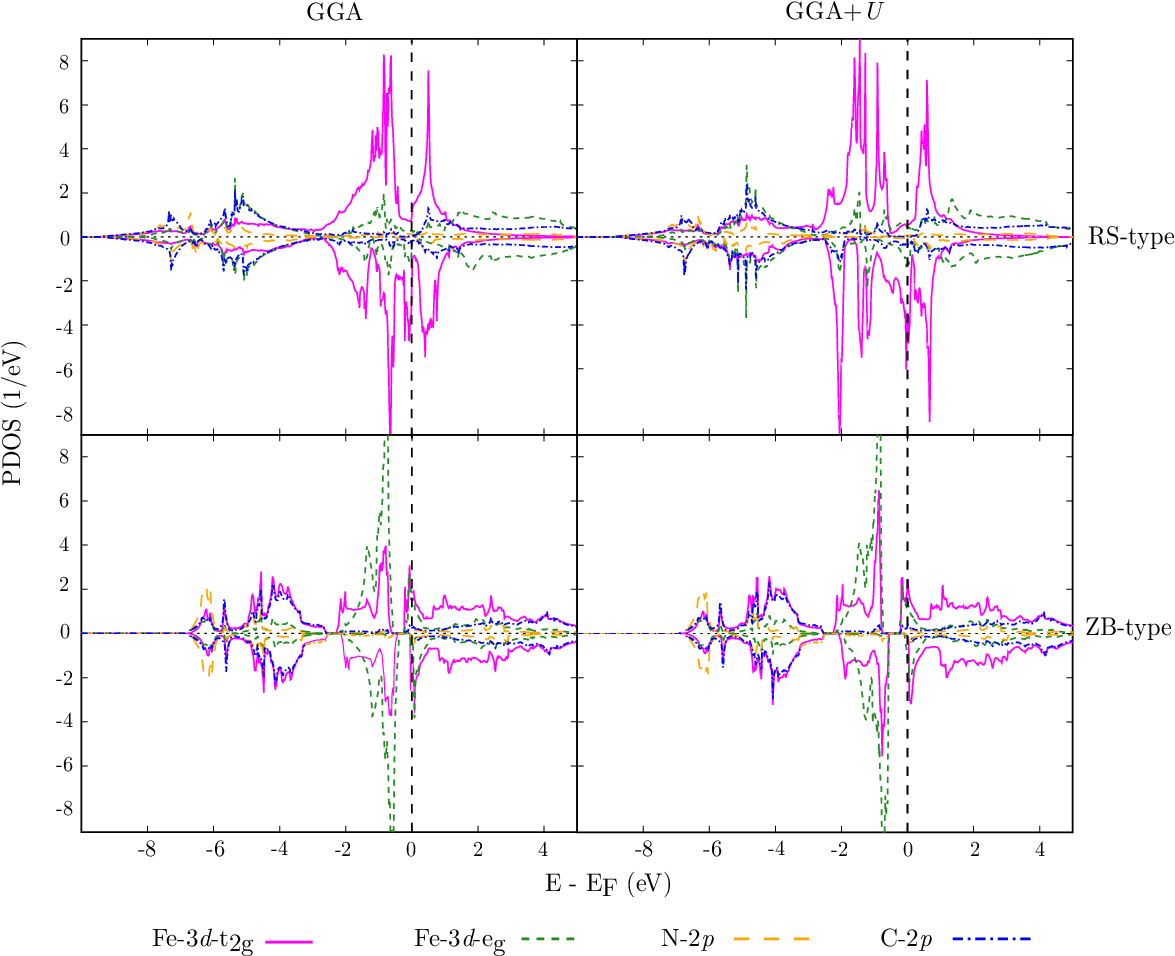}
\caption{(Color online) Site-, orbital-, and spin-projected density of 
         states (DOS) of $ {\rm FeC_{0.75}N_{0.25}} $ in the rocksalt 
         (RS) and the zincblende (ZB) structures.}
\label{fig3}
\end{center}
\end{figure*}

Next we consider $ {\rm FeC_{0.75}N_{0.25}} $, where one of the four 
carbon atoms in the conventional cell has been replaced by nitrogen. 
According to Table~\ref{table2} this leads to finite magnetic moment.  
Whereas in the rocksalt structure stable ferromagnetic order is 
observed, the ferromagnetic and non-magnetic states are energetically 
almost degenerate in the zincblende structure. Calculated DOS of both 
structure types are displayed in Fig.~\ref{fig3}. 
Overall the sequence of bands is similar to that found for $ {\rm FeC} $ 
as shown in Fig.~\ref{fig3}. As expected the N $ 2p $ states are found 
in the same energy regions as are the C $ 2p $ states. In addition, we 
find again the separation of the Fe $ 3d $ states into their $ e_g $ 
and $ t_{2g} $ manifolds due to the strong overlap with the ligand $ 2p $ 
states and the octahedral and tetrahedral crystal field of the rocksalt- 
and zincblende-type structure, respectively. However, deviations from 
the results observed for $ {\rm FeC} $ arise from the increased band 
filling leading to a energetic downshift of all bands. As a consequence, 
$ {\rm FeC_{0.75}N_{0.25}} $ is found metallic in the rocksalt-type 
structure and is at the verge of becoming a half-metallic ferromagnet in 
the zincblende-type structure, i.e., the spin-up bands become metallic, 
whereas the spin-down bands is found close to semiconducting. From the 
GGA$+U$ calculations the spin-down DOS at the Fermi level is reduced and 
the compound even closer to the half-metallic ferromagnetic state. As a 
result, $ {\rm FeC_{0.75}N_{0.25}} $ turns out to serve as a promising 
candidate for spintronics applications. 

\begin{figure*}[htb]
\begin{center}
\includegraphics[width=0.8\textwidth,height=10cm]{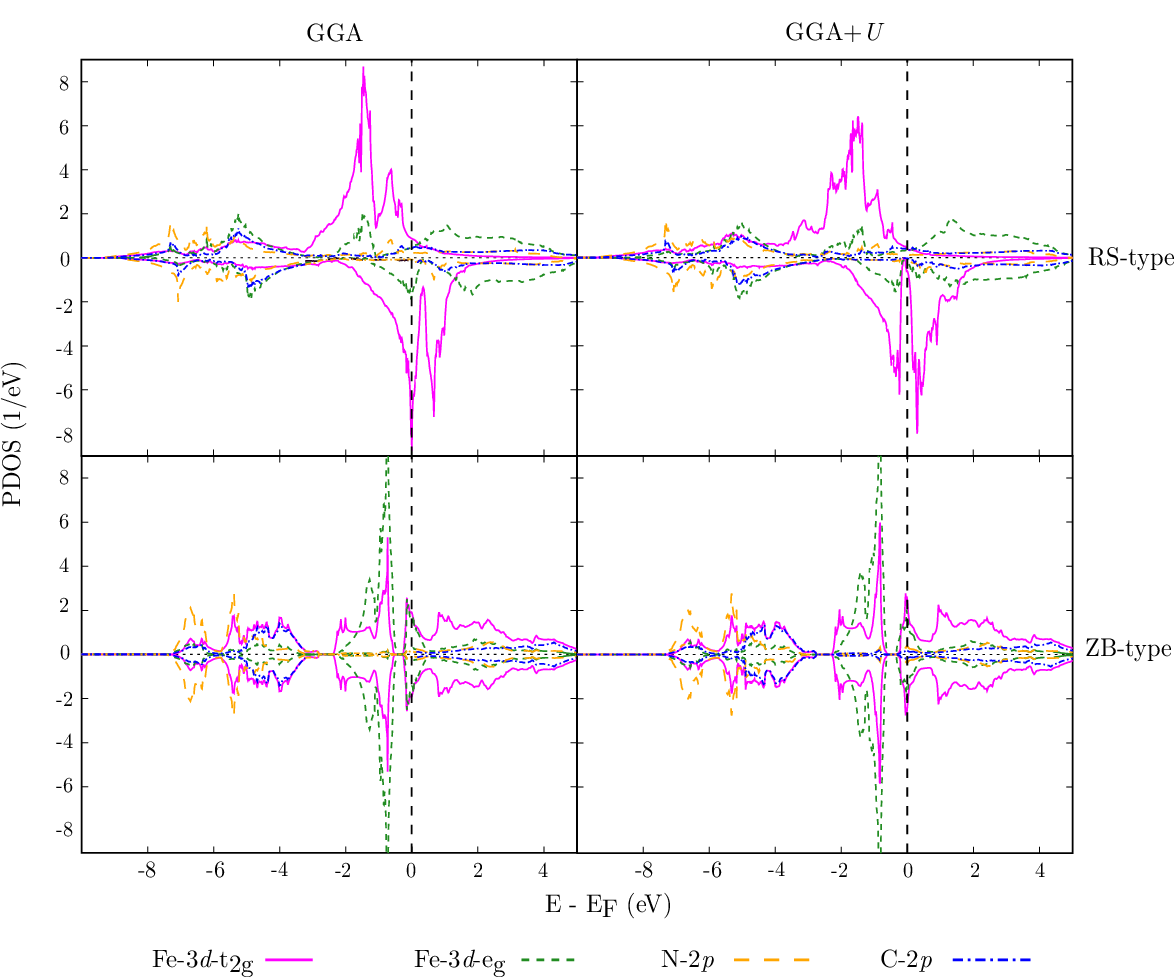}
\caption{(Color online) Site-, orbital-, and spin-projected density of 
         states (DOS) of $ {\rm FeC_{0.50}N_{0.50}} $ in the rocksalt 
         (RS) and the zincblende (ZB) structures.}
\label{fig4}
\end{center}
\end{figure*}

\begin{figure*}[htb]
\begin{center}
\includegraphics[width=0.8\textwidth,height=10cm]{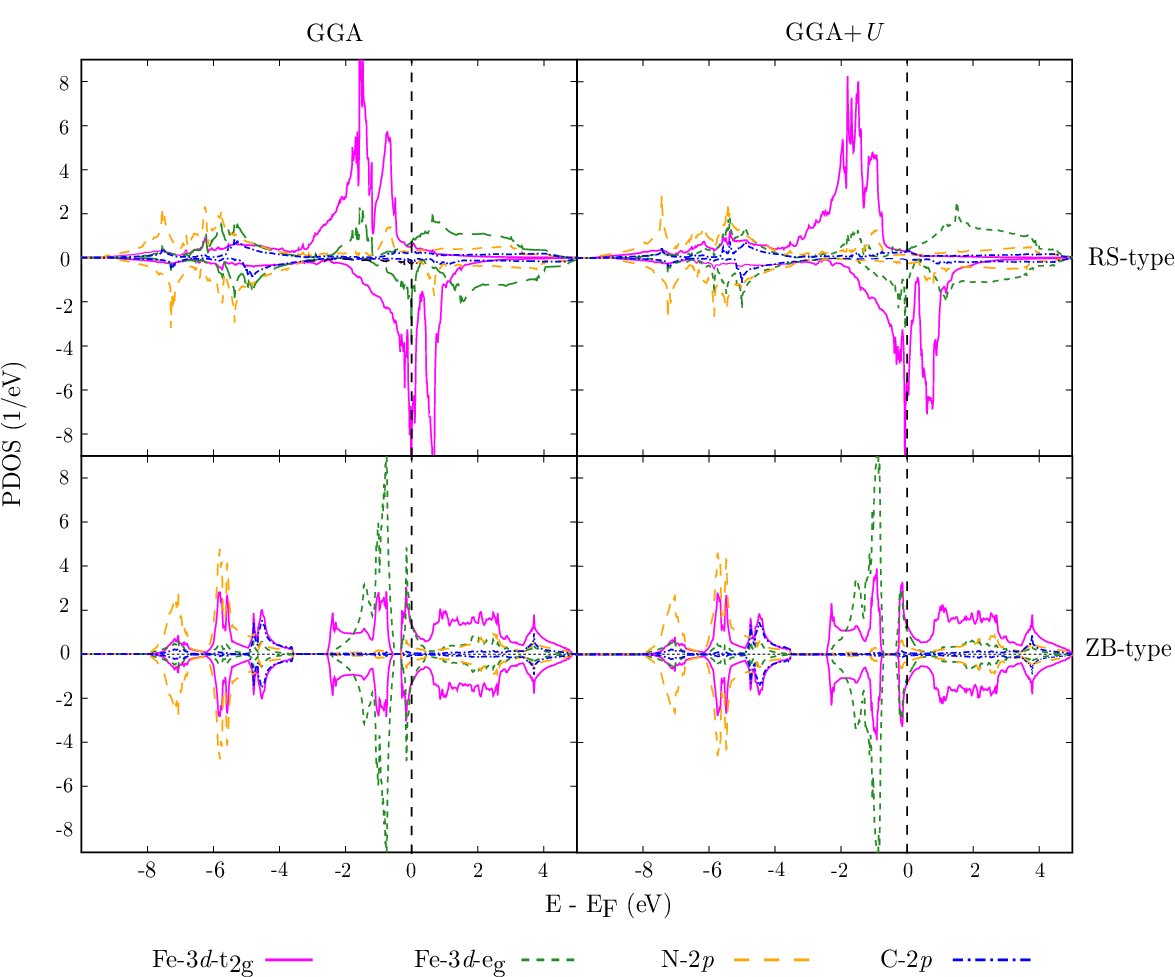}
\caption{(Color online) Site-, orbital-, and spin-projected density of 
         states (DOS) of $ {\rm FeC_{0.25}N_{0.75}} $ in the rocksalt 
         (RS) and the zincblende (ZB) structures.}
\label{fig5}
\end{center}
\end{figure*}

The trend on going from $ {\rm FeC} $ to $ {\rm FeC_{0.75}N_{0.25}} $ is 
continued for ${\rm FeC_{0.5}N_{0.5}} $ and $ {\rm FeC_{0.25}N_{0.75}} $. 
The corresponding DOS are shown in Figs.~\ref{fig4} 
and \ref{fig5}, respectively. 
Again the same sequence of bands and the same crystal-field splitting 
as described before are observed. However, due to the further increased 
band filling and the vanishing spin-polarization of the zincblende-type 
compounds true metallic behavior is observed. In contrast, the increase 
of the magnetic moment in the rocksalt structure as discussed in the 
context of Table~\ref{table2} causes an increased spin splitting. As a 
consequence, the spin-up Fe $ 3d $ $ t_{2g} $ bands are (almost) 
completely filled while the spin-down bands of this manifold move to 
higher energies. 

\begin{figure*}[htb]
\begin{center}
\includegraphics[width=0.8\textwidth,height=10cm]{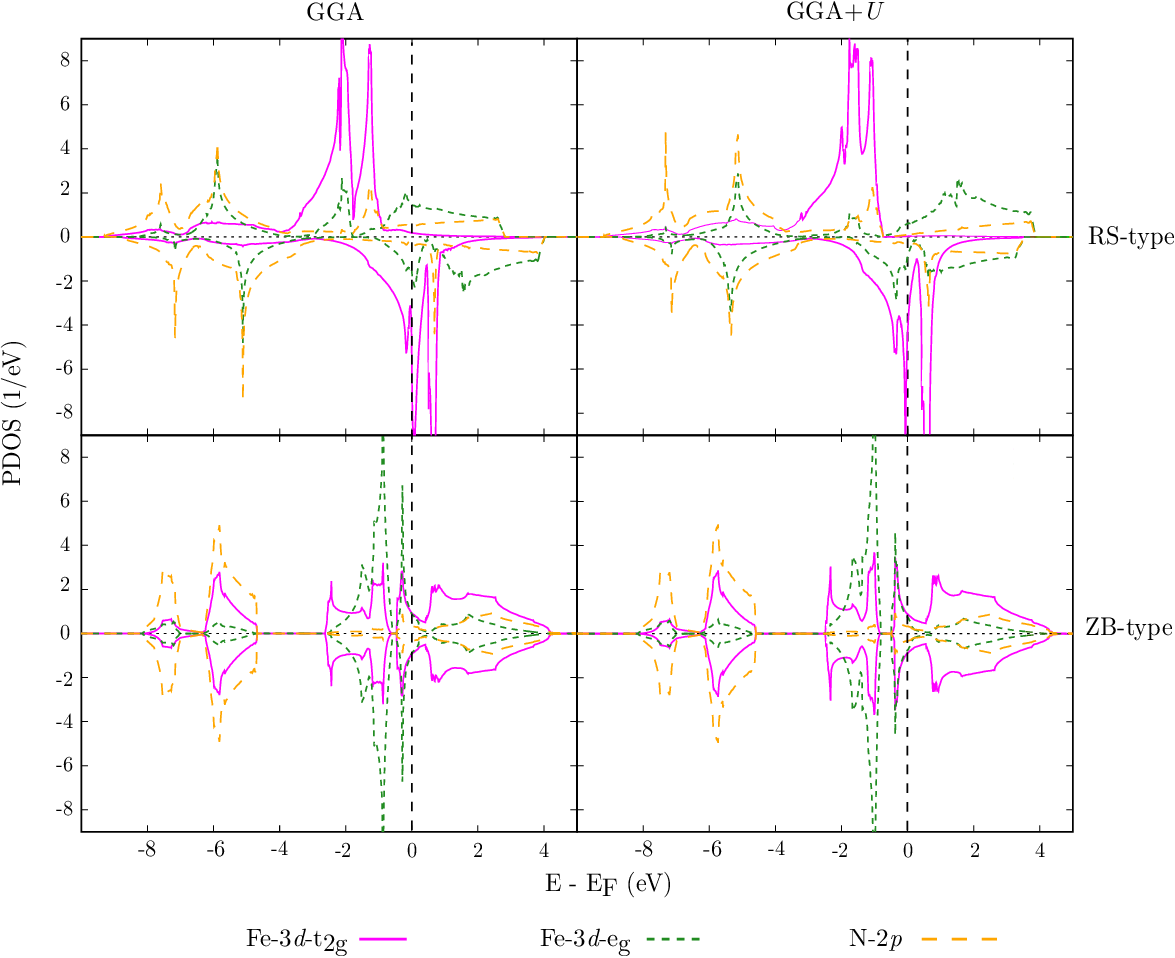}
\caption{(Color online) Site-, orbital-, and spin-projected density of 
         states (DOS) of $ {\rm FeN} $ in the rocksalt (RS-type) and the 
         zincblende (ZB-type) structures}
\label{fig6}
\end{center}
\end{figure*}

Finally, the electronic structure of pure iron mononitride (FeN) is
shown in Fig.~\ref{fig6}. 
As before, the overall trends of the densities of states outlined above 
are continued. In particular, $ {\rm FeN} $ exhibits metallic behavior 
for both structures as well as ferromagnetic order and vanishing magnetism 
in the rocksalt and zincblende structure, respectively.

\section{Summary and Conclusion}
\label{conclusion}

The structural, electronic, and magnetic properties of the ordered 
iron carbonitrides with formulas $ {\rm FeC_{1-x}N_x} $, 
$ {\rm (x = 0,0.25,0.5,0.75,1)i} $ have been investigated using 
first-principles calculations as based on density functional theory 
within the GGA and GGA$+U$ approximations to exchange and correlation. 
Computations have been carried out using plane-wave and spherical-wave 
basis sets as implemented in the VASP and ASW method, respectively. 

Structural optimizations show that for all compositions the zincblende 
structure is preferred over the rocksalt structure in agreement with 
experimental data for $ {\rm FeN} $ but in disagreement with  
measurements on $ {\rm FeC} $ thin films. However, our results 
show preference of the rocksalt structure at increased pressures 
for all compositions. Due to volume increase and decrease of the 
rocksalt- and zincblende-type cells, respectively, on going from 
$ {\rm FeC} $ to $ {\rm FeN} $ the critical pressure is expected 
to decrease with increasing nitrogen content. 

In all cases transition from the zincblende-based structure to the 
rocksalt-type structure is accompanied by a transition to stable 
ferromagnetic order. Site-, orbital-, and spin-resolved densities 
of states reveal metallic behavior for both structure types and all 
compositions except for zincblende $ {\rm FeC} $, which is a 
semiconductor with a calculated band gap of 0.6~eV, and 
$ {\rm FeC_{0.75}N_{0.25}} $, which is at the verge of a half-metallic 
ferromagnet. In all situations, Fe $ 3d $ states experience strong 
crystal field splitting into their $ e_g $ and $ t_{2g} $ manifolds. 

Taking into considerations electronic correlations via the GGA$+U$ 
approach does not considerably alter the overall picture but leads 
to similar magnetic moments and partial densities of states as the 
GGA calculations in most cases. However, while this holds especially 
for the zincblende-type structures, detailed analysis of the densities 
of states obtained for the rocksalt-type structures reveals stronger 
reorderings. 

To conclude, our investigation provides a deeper understanding of the 
interplay between structural, electronic, and magnetic properties of 
the mixed iron carbonitrides, which may improve tailoring these properties 
via well-directed synthesis routes.


\begin{thebibliography}{}

\bibitem{Navinsek01}
B.\ Navinsek and S.\ Seal,
\textit{Transition metal nitride functional coatings}, 
JOM {\bf 53}, 51 (2001).

\bibitem{Levy73}
R.\ Levy and M.\ Boudart,
Science {\bf 181}, 547 (1973).

\bibitem{Zhong16}
Y.\ Zhong, X.\ Xia, F.\ Shi, J.\ Zhan, J.\ Tu, and H.\ J.\ Fan,
Adv.\ Sci.\ {\bf 3}, 1500286 (2016). 

\bibitem{Kapoor95}
R.\ Kapoor, S.\ T.\ Oyama, B.\ Friihberger, B.\ D.\ DeVries, and J.\ G.\ Chen, 
Catalysis Letters.\ {\bf 34}, 179 (1995).

\bibitem{Eslamloo96}
M.\ Eslamloo-Grami and Z.\ A.\ Munir,
{\em The synthesis of titanium nitride and titanium carbonitride by 
     self-propagating combustion}, 
in: Oyama, S.T. (ed), 
    {\em The Chemistry of Transition Metal Carbides and Nitrides} 
    (Springer, Dordrecht 1996), pp.\ 215-232. 

\bibitem{Yang18}
Y.\ Yang, Y.\ Wang, M.\ Yao, X.\ Wanga, and H.\ Huang,
Phys.\ Chem.\ Chem.\ Phys.\ {\bf 20}, 30231 (2018).

\bibitem{Hlavacek91}
V.\ Hlavacek,
Ceram.\ Bull.\ {\bf 70}, 240 (1991).

\bibitem{Andrievskii81}
R.\ A.\ Andrievskii,
Powder.\ Metall.\ Met.\ Ceram.\ {\bf 20}, 217 (1981).

\bibitem{Eberhart96}
M.\ E.\ Eberhart and J.\ M.\ MacLaren,
{\em The origins of the similarities between late transition metals and 
     early transition metal monocarbides}, 
in: Oyama, S.T. (ed), 
    {\em The Chemistry of Transition Metal Carbides and Nitrides} 
    (Springer, Dordrecht 1996), pp.\ 107-120. 

\bibitem{Houari07}
A.\ Houari, S.\ F.\ Matar, M.\ A.\ Belkhir, and M.\ Nakhl,
Phys.\ Rev.\ B {\bf 75}, 064420 (2007).

\bibitem{Houari07_bis}
S.\ F.\ Matar, A.\ Houari, and M.\ A.\ Belkhir,
Phys.\ Rev.\ B {\bf 75}, 245109 (2007).

\bibitem{Houari08}
A.\ Houari, S.\ F.\ Matar, and M.\ A.\ Belkhir,
Comp.\ Mat.\ Sci.\ {\bf 43}, 392 (2008).

\bibitem{Mavromaras94}
A.\ Mavromaras, S.\ Matar, B.\ Siberchicot, and D.\ Demazeau,
J.\ Magn.\ Magn.\ Mater.\ {\bf 134}, 34 (1994).

\bibitem{Houari10}
A.\ Houari, S.\ F.\ Matar, and M.\ A.\ Belkhir,
J.\ Magn.\ Magn.\ Mater.\ {\bf 322}, 658 (2010).

\bibitem{Benissad21}
F.\ Benissad and A.\ Houari,
phys.\ stat.\ solidi (b) {\bf 258}, 2000241 (2021).

\bibitem{Oueldennaoua85}
A.\ Oueldennaoua, E.\ Bauer-Grosse, M.\ Foos, and C.\ Frantz,
Scr.\ Metall.\ {\bf 19}, 1503 (1985)

\bibitem{Nakagawa91}
H.\ Nakagawa, S.\ Nasu, M.\ Takahashi, and F.\ Kanamaru,
Hyperfine Interact.\ {\bf 69}, 455 (1991)

\bibitem{Rissanen98}
L.\ Rissanen, M.\ Neubauer, K.\ P.\ Lieb, and P.\ Schaaf,
J.\ Alloys Comp.\ {\bf 274}, 74 (1998)

\bibitem{Suzuki93}
K.\ Suzuki, H.\ Morita, T.\ Kaneko, H.\ Yoshida, and H.\ Fujimori,
J.\ Alloys Comp.\ {\bf 201}, 11 (1993).

\bibitem{Hinomura98}
T.\ Hinomura and S.\ Nasu,
Hyperfine Interact.\ {\bf 111}, 221 (1998)

\bibitem{Clark17}
W.\ P.\ Clark, S.\ Steinberg, R.\ Dronskowski, C.\ McCammon, I.\ Kupenko, 
M.\ Bykov, L.\ Dubrovinsky, L.\ G.\ Akselrud, U.\ Schwarz, and R.\ Niewa,
Chemie Intern.\ Ed.\ {\bf 56}, 7302 (2017)

\bibitem{Wang16}
Q.\ Wang, K.\ E.\ German, A.\ R.\ Oganov, H.\ Dong, O.\ D.\ Feya, 
Y.\ V.\ Zubavichus, and V.\ Y.\ Murzin,
RSC Adv.\ {\bf 6}, 16197 (2016)

\bibitem{Oyama96}
S.\ Oyama,
{\em Introduction to the chemistry of transition metal carbides and nitrides}, 
in: Oyama, S.T. (ed), 
    {\em The Chemistry of Transition Metal Carbides and Nitrides} 
    (Springer, Dordrecht 1996), pp.\ 107-120. 

\bibitem{Cusenza09}
S.\ Cusenza and P.\ Schaaf,
Mat.\ Lett.\ {\bf 63}, 1445 (2009)

\bibitem{Haglund91}
J.\ H\"aglund, G.\ Grimvall, T.\ Jarlborg, and A.\ F.\ Guillermet,
Phys.\ Rev.\ B {\bf 43}, 14400 (1991)

\bibitem{Haglund93}
J.\ H\"aglund, A.\ F.\ Guillermet, G.\ Grimvall, and M.\ K\"orling,
Phys.\ Rev.\ B {\bf 48}, 11685 (1993).

\bibitem{Paduani08}
C.\ Paduani
J.\ Phys.: Condens.\ Matter {\bf 20} 225014 (2008).

\bibitem{Liu16}
X.\ W.\ Liu, S.\ Zhao, Y.\ Meng, Q.\ Peng, A.\ K.\ Dearden, C.\ F.\ Huo, 
Y.\ Yang, Y.\ W.\ Li, and X.\ D.\ Wen,
Sci.\ Rep.\ {\bf 6}, 26184 (2016)

\bibitem{Byeong06}
B.\ J.\ Lee,
Acta Mater.\ {\bf 54} 701 (2006)

\bibitem{Szymanski19}
N.\ Szymanski, I.\ Khatri, J.\ Amar, D.\ Gall, and S.\ Khare,
J.\ Mat.\ Chem.\ C {\bf 7}, 12619 (2019)

\bibitem{Filippetti99}
A.\ Filippetti and W.\ E.\ Pickett,
Phys.\ Rev.\ B {\bf 59}, 8397 (1999)

\bibitem{Kong00}
Y.\ Kong,
J.\ Phys.: Condens.\ Matter {\bf 12}, 4161 (2000)

\bibitem{Eck99}
B.\ Eck, R.\ Dronskowski, M.\ Takahashi, and S.\ Kikawa,
J.\ Mater.\ Chem.\ {\bf 9}, 1527 (1999).

\bibitem{Lukashev04}
P.\ Lukashev and W.\ R.\ L.\ Lambrecht,
Phys.\ Rev.\ B {\bf 70}, 245205 (2004).

\bibitem{Sharina19}
L.\ Sharina, X.\ Cui, Z.\ F.\ Liu, and T.\ L.\ Song,
J.\ Alloys Comp.\ {\bf 771}, 322 (2019)

\bibitem{AbdelRahman04}
A.\ M.\ Abdel Rahman, F.\ M.\ EI Hossary, T.\ Fitz, N.\ Z.\ Negm, F.\ Prokert, 
M.\ T.\ Pham, E.\ Richter, and W.\ Moller,
Surf.\ Coat.\ Technol.\ {\bf 183}, 268 (2004)

\bibitem{Zhao96}
X.\ Q.\ Zhao, Y.\ Liang, Z.\ Q.\ Hu, and B.\ X.\ Liu
J.\ Appl.\ Phys.\ {\bf 79}, 7915 (1996)

\bibitem{Leineweber01}
A.\ Leineweber, H.\ Jacobs, F.\ H\"uning, H.\ Lueken, and W.\ Kockelmann,
J.\ Alloys Comp.\ {\bf 316}, 21 (2001)

\bibitem{Yan12}
M.\ F.\ Yan, Y.\ Q.\ Wu, H.\ T.\ Chen, R.\ L.\ Liu, and M.\ Zhang,
Physica B {\bf 407}, 4104 (2012)

\bibitem{Chen14}
H.\ T.\ Chen and M.\ F.\ Yan,
Phys.\ Lett.\ A {\bf 378}, 270 (2014)

\bibitem{DFT1}
P.\ Hohenberg and W.\ Kohn,
Phys.\ Rev.\ {\bf 136}, B864 (1964).

\bibitem{DFT2}
W.\ Kohn and L.\ J.\ Sham,
Phys.\ Rev.\ {\bf 140}, A1133 (1965).

\bibitem{vasp}
G.~Kresse and J.~Furthm\"uller,
Phys. Rev. B {\bf 54}, 11169 (1996);
Comput.\ Mater.\ Sci.\ {\bf 6}, 15 (1996).

\bibitem{perdew96a}
J.\ P.\ Perdew, K.\ Burke, and M.\ Ernzerhof,
Phys.\ Rev.\ Lett.\ {\bf 77}, 3865 (1996).

\bibitem{paw}
P.~E.~Bl\"ochl,
Phys. Rev. B {\bf 50}, 17953 (1994).
    
\bibitem{vasppaw}
G.~Kresse and D.~Joubert,
Phys. Rev. B {\bf 59}, 1758 (1999).

\bibitem{aswrev}
V.\ Eyert,
Int.\ J.\ Quantum Chem.\ {\bf 77}, 1007 (2000).

\bibitem{aswbook}
V.\ Eyert,
{\em The Augmented Spherical Wave Method},
Lect.\ Notes Phys.\ {\bf 849} (Springer, Berlin Heidelberg 2013).

\bibitem{CA}
V.\ Eyert,
J.\ Comput.\ Phys.\ {\bf 124}, 271 (1996).

\bibitem{bloechl94}
P.\ E.\ Bl\"ochl, O.\ Jepsen, and O.\ K.\ Andersen,
Phys.\ Rev.\ B {\bf 49}, 16223 (1994).

\bibitem{Himmetoglu13}
B.\ Himmetoglu, A.\ Floris, S.\ de Gironcoli, and M.\ Cococcioni,
Int.\ J.\ Quantum Chem.\ {\bf 114}, 14 (2014).

\bibitem{Anisimov91}
V.\ I.\ Anisimov, J.\ Zaanen, and O.\ K.\ Andersen,
Phys.\ Rev.\ B {\bf 44}, 943 (1991).

\bibitem{Anisimov93}
V.\ I.\ Anisimov, I.\ V.\ Solovyev, M.\ A.\ Korotin, M.\ T.\ Czyzyk, 
and G.\ A.\ Sawatzky,
Phys.\ Rev.\ B {\bf 48}, 16929 (1993).

\bibitem{Gunnarsson89}
O.\ Gunnarsson, O.\ K.\ Andersen, O.\ Jepsen, and J. Zaanen,
Phys.\ Rev.\ B {\bf 39}, 1708 (1989).

\bibitem{Hybertsen89}
M.\ Hybertsen, M.\ Schl\"uter, and N.\ E.\ Christensen,
Phys.\ Rev.\ B {\it 39}, 9028 (1989).

\bibitem{Gunnarsson90}
O.\ Gunnarsson,
Phys.\ Rev.\ B {\bf 41}, 514 (1990).

\bibitem{Springer98}
M.\ Springer and F.\ Aryasetiawan,
Phys.\ Rev.\ B {\bf 57}, 4364 (1998).

\bibitem{Kotani00}
T.\ Kotani,
J. Phys.: Condens. Matter {\bf 12}, 2413 (2000).

\bibitem{Aryasetiawan06}
F.\ Aryasetiawan, K. Karlsson, O. Jepsen, and U. Sch\"onberger,
Phys.\ Rev.\ B {\bf 74}, 125106 (2006).

\bibitem{Cococcioni04}
M.\ Cococcioni, and S.\ de Gironcoli,
Phys.\ Rev.\ B {\bf 71}, 035105 (2004).

\bibitem{Fang99}
Z.\ Fang, I.\ V.\ Solovyev, H.\ Sawada, and K.\ Terakura,
Phys.\ Rev.\ B {\bf 59}, 762 (1999).

\bibitem{Fang98}
Z.\ Fang, K.\ Terakura, H.\ Sawada, T.\ Miyazaki, and I.\ Solovyev,
Phys.\ Rev.\ Letters {\bf 81}, 1027 (1998).

\bibitem{Mazin97}
I.\ I.\ Mazin and V.\ I.\ Anisimov,
Phys.\ Rev.\ B {\bf 55}, 12822 (1997).
    
\bibitem{mohn03}
P.\ Mohn,
{\em Magnetism in the Solid State: An Introduction},
Solid State Sciences {\bf 134} (Springer, Berlin Heidelberg 2006). 

\end{thebibliography}
\end{document}